\documentclass[longauth,letter]{aa}

\usepackage{graphicx}
\usepackage{natbib}
\usepackage{scalerel}
\usepackage[normalem]{ulem}
\usepackage{amssymb}    
\usepackage{multirow}

\usepackage[table]{xcolor}

\usepackage{txfonts}
\usepackage[pdfencoding=auto,psdextra]{hyperref}
\hypersetup{
    colorlinks=true,
    linkcolor=blue,
    filecolor=magenta,      
    urlcolor=blue,
    citecolor=blue
}
\makeatletter
\renewcommand*\aa@pageof{, page \thepage{} of \pageref*{LastPage}}
\makeatother

\usepackage[utf8]{inputenc}

\renewcommand{\linenumbers}[0]{}

\usepackage{euclid}
\usepackage{orcidlink}
\usepackage{soul}

\DeclareUrlCommand\codetext{\urlstyle{tt}}
\newcommand{\codemath}[1]{\text{\codetext{#1}}}
\DeclareRobustCommand{\code}{%
  \ifmmode\expandafter\codemath\else\expandafter\codetext\fi}

\newcommand{\Gaia}{\textit{Gaia}\xspace}
\newcommand{\LSST}{LSST\xspace}

\DeclareSIUnit\kpc{\kilo\parsec}
\DeclareSIUnit\pc{\parsec}
\DeclareSIUnit\Gyr{\giga\year}
\DeclareSIUnit\Myr{\mega\year}
\DeclareSIUnit\mas{mas}

\newcommand{\feh}{\ensuremath{[\mathrm{Fe/H}]}\xspace}

\newcommand{\RA}{\ensuremath{\mathrm{RA}}\xspace}
\newcommand{\Dec}{\ensuremath{\mathrm{Dec}}\xspace}

\newcommand{\width}{\ensuremath{w}\xspace}

\newcommand{\healpix}{\code{HEALPix}\xspace}

\newcommand{\AAU}{AAU\xspace}

\newcommand{\ncand}{10\xspace}

\newcommand{\defcandname}[2]{\expandafter\newcommand\csname candname-#1\endcsname{#2}}
\newcommand{\candname}[1]{%
  \ifcsname candname-#1\endcsname\csname candname-#1\endcsname
  \else\textcolor{red}{CANDNAME\_#1}\fi\xspace}
\defcandname{1}{Igues}
\defcandname{2}{Duwamish}
\defcandname{2415}{Duwamish}
\defcandname{2_4_15}{Duwamish}
\defcandname{5}{Platte}
\defcandname{6}{Huchet}
\defcandname{7}{Mandovi}
\defcandname{8}{Severn}
\defcandname{13}{Langevin}
\defcandname{16}{Tarn-Garonne}
\defcandname{1617}{Tarn-Garonne}
\defcandname{16_17}{Tarn-Garonne}
\defcandname{21}{Isère}
\defcandname{25}{Lot}

\begin{document}

\title{\Euclid: Data Release 1 (DR1) -- Discovery of new stellar streams in the Milky Way halo\thanks{This paper is published on behalf of the Euclid Consortium.}}    


\newcommand{\orcid}[1]{} 
\author{M.~Pelissier\orcid{0009-0001-2776-0945}\thanks{\email{pelissier@lpsc.in2p3.fr}}\inst{\ref{aff1}}
\and P.~S.~Ferguson\orcid{0000-0001-6957-1627}\inst{\ref{aff2}}
\and A.~Pai\orcid{0009-0008-9641-6065}\inst{\ref{aff3},\ref{aff4},\ref{aff5},\ref{aff1}}
\and M.~Kuna\orcid{0000-0002-3598-2847}\inst{\ref{aff1}}
\and A.~Drlica-Wagner\orcid{0000-0001-8251-933X}\inst{\ref{aff6},\ref{aff4},\ref{aff7},\ref{aff5}}
\and J.~F.~Macias-Perez\orcid{0000-0002-5385-2763}\inst{\ref{aff1}}
\and D.~Maurin\orcid{0000-0002-5331-0606}\inst{\ref{aff1}}
\and N.~Shipp\orcid{0000-0003-2497-091X}\inst{\ref{aff2}}
\and W.~Cerny\orcid{0000-0003-1697-7062}\inst{\ref{aff8}}
\and C.~Baccigalupi\orcid{0000-0002-8211-1630}\inst{\ref{aff9},\ref{aff10},\ref{aff11},\ref{aff12}}
\and R.~Bender\orcid{0000-0001-7179-0626}\inst{\ref{aff13},\ref{aff14}}
\and A.~Biviano\orcid{0000-0002-0857-0732}\inst{\ref{aff10},\ref{aff9}}
\and M.~Brescia\orcid{0000-0001-9506-5680}\inst{\ref{aff15},\ref{aff16}}
\and V.~Capobianco\orcid{0000-0002-3309-7692}\inst{\ref{aff17}}
\and C.~Carbone\orcid{0000-0003-0125-3563}\inst{\ref{aff18}}
\and M.~Castellano\orcid{0000-0001-9875-8263}\inst{\ref{aff19}}
\and A.~Cimatti\inst{\ref{aff20}}
\and C.~Colodro-Conde\inst{\ref{aff21}}
\and G.~Congedo\orcid{0000-0003-2508-0046}\inst{\ref{aff22}}
\and C.~J.~Conselice\orcid{0000-0003-1949-7638}\inst{\ref{aff23}}
\and L.~Conversi\orcid{0000-0002-6710-8476}\inst{\ref{aff24},\ref{aff25}}
\and J.-C.~Cuillandre\orcid{0000-0002-3263-8645}\inst{\ref{aff26}}
\and C.~Dolding\orcid{0009-0003-7199-6108}\inst{\ref{aff27}}
\and R.~Farinelli\inst{\ref{aff28}}
\and S.~Ferriol\inst{\ref{aff29}}
\and F.~Finelli\orcid{0000-0002-6694-3269}\inst{\ref{aff28},\ref{aff30}}
\and N.~Fourmanoit\orcid{0009-0005-6816-6925}\inst{\ref{aff31}}
\and E.~Franceschi\orcid{0000-0002-0585-6591}\inst{\ref{aff28}}
\and L.~Gabarra\orcid{0000-0002-8486-8856}\inst{\ref{aff32}}
\and F.~Grupp\inst{\ref{aff13},\ref{aff14}}
\and S.~V.~H.~Haugan\orcid{0000-0001-9648-7260}\inst{\ref{aff33}}
\and S.~Hemmati\orcid{0000-0003-2226-5395}\inst{\ref{aff34}}
\and H.~Hoekstra\orcid{0000-0002-0641-3231}\inst{\ref{aff35}}
\and K.~Jahnke\orcid{0000-0003-3804-2137}\inst{\ref{aff36}}
\and M.~Jhabvala\inst{\ref{aff37}}
\and B.~Kubik\orcid{0009-0006-5823-4880}\inst{\ref{aff29}}
\and M.~Kunz\orcid{0000-0002-3052-7394}\inst{\ref{aff38}}
\and S.~Ligori\orcid{0000-0003-4172-4606}\inst{\ref{aff17}}
\and P.~B.~Lilje\orcid{0000-0003-4324-7794}\inst{\ref{aff33}}
\and M.~Magliocchetti\orcid{0000-0001-9158-4838}\inst{\ref{aff39}}
\and E.~Medinaceli\orcid{0000-0002-4040-7783}\inst{\ref{aff28}}
\and A.~Mora\orcid{0000-0002-1922-8529}\inst{\ref{aff40}}
\and F.~Pasian\orcid{0000-0002-4869-3227}\inst{\ref{aff10}}
\and W.~J.~Percival\orcid{0000-0002-0644-5727}\inst{\ref{aff41},\ref{aff42},\ref{aff43}}
\and M.~Poncet\inst{\ref{aff44}}
\and L.~A.~Popa\inst{\ref{aff45}}
\and A.~Renzi\orcid{0000-0001-9856-1970}\inst{\ref{aff46},\ref{aff47}}
\and F.~Rizzo\orcid{0000-0002-9407-585X}\inst{\ref{aff10}}
\and R.~Saglia\orcid{0000-0003-0378-7032}\inst{\ref{aff14},\ref{aff13}}
\and P.~Schneider\orcid{0000-0001-8561-2679}\inst{\ref{aff48}}
\and P.~Tallada-Cresp\'{i}\orcid{0000-0002-1336-8328}\inst{\ref{aff49},\ref{aff50}}
\and S.~Toft\orcid{0000-0003-3631-7176}\inst{\ref{aff51},\ref{aff52}}
\and R.~Toledo-Moreo\orcid{0000-0002-2997-4859}\inst{\ref{aff53}}
\and J.~Valiviita\orcid{0000-0001-6225-3693}\inst{\ref{aff54},\ref{aff55}}
\and T.~Vassallo\orcid{0000-0001-6512-6358}\inst{\ref{aff10},\ref{aff56}}
\and Y.~Wang\orcid{0000-0002-4749-2984}\inst{\ref{aff34}}
\and J.~Weller\orcid{0000-0002-8282-2010}\inst{\ref{aff14},\ref{aff13}}
\and J.~Garc\'ia-Bellido\orcid{0000-0002-9370-8360}\inst{\ref{aff57}}
\and K.~Tanidis\orcid{0000-0001-9843-5130}\inst{\ref{aff58}}}
										   
\institute{Univ. Grenoble Alpes, CNRS, Grenoble INP, LPSC-IN2P3, 53, Avenue des Martyrs, 38000 Grenoble, France\label{aff1}
\and
Department of Astronomy and DiRAC Institute, University of Washington, Seattle, WA 98195, USA\label{aff2}
\and
Department of Physics, University of Chicago, 5640 South Ellis Avenue, Chicago, IL, 60637, USA\label{aff3}
\and
Kavli Institute for Cosmological Physics, University of Chicago, Chicago, IL 60637, USA\label{aff4}
\and
NSF-Simons AI Institute for the Sky (SkAI), 172 E. Chestnut St., Chicago, IL 60611, USA\label{aff5}
\and
Fermi National Accelerator Laboratory, MS209, P.O. Box 500, Batavia, IL, 60510, USA\label{aff6}
\and
Department of Astronomy and Astrophysics, University of Chicago, 5640 South Ellis Avenue, Chicago, IL 60637, USA\label{aff7}
\and
Department of Astronomy, Yale University, New Haven, CT 06520, USA\label{aff8}
\and
IFPU, Institute for Fundamental Physics of the Universe, via Beirut 2, 34151 Trieste, Italy\label{aff9}
\and
INAF-Osservatorio Astronomico di Trieste, Via G. B. Tiepolo 11, 34143 Trieste, Italy\label{aff10}
\and
INFN, Sezione di Trieste, Via Valerio 2, 34127 Trieste TS, Italy\label{aff11}
\and
SISSA, International School for Advanced Studies, Via Bonomea 265, 34136 Trieste TS, Italy\label{aff12}
\and
Max Planck Institute for Extraterrestrial Physics, Giessenbachstr. 1, 85748 Garching, Germany\label{aff13}
\and
Universit\"ats-Sternwarte M\"unchen, Fakult\"at f\"ur Physik, Ludwig-Maximilians-Universit\"at M\"unchen, Scheinerstr.~1, 81679 M\"unchen, Germany\label{aff14}
\and
Department of Physics "E. Pancini", University Federico II, Via Cinthia 6, 80126, Napoli, Italy\label{aff15}
\and
INAF-Osservatorio Astronomico di Capodimonte, Via Moiariello 16, 80131 Napoli, Italy\label{aff16}
\and
INAF-Osservatorio Astrofisico di Torino, Via Osservatorio 20, 10025 Pino Torinese (TO), Italy\label{aff17}
\and
INAF-IASF Milano, Via Alfonso Corti 12, 20133 Milano, Italy\label{aff18}
\and
INAF-Osservatorio Astronomico di Roma, Via Frascati 33, 00078 Monteporzio Catone, Italy\label{aff19}
\and
Dipartimento di Fisica e Astronomia "Augusto Righi" - Alma Mater Studiorum Universit\`a di Bologna, Viale Berti Pichat 6/2, 40127 Bologna, Italy\label{aff20}
\and
Instituto de Astrof\'{\i}sica de Canarias, E-38205 La Laguna, Tenerife, Spain\label{aff21}
\and
Institute for Astronomy, University of Edinburgh, Royal Observatory, Blackford Hill, Edinburgh EH9 3HJ, UK\label{aff22}
\and
Jodrell Bank Centre for Astrophysics, Department of Physics and Astronomy, University of Manchester, Oxford Road, Manchester M13 9PL, UK\label{aff23}
\and
European Space Agency/ESRIN, Largo Galileo Galilei 1, 00044 Frascati, Roma, Italy\label{aff24}
\and
ESAC/ESA, Camino Bajo del Castillo, s/n., Urb. Villafranca del Castillo, 28692 Villanueva de la Ca\~nada, Madrid, Spain\label{aff25}
\and
Universit\'e Paris-Saclay, Universit\'e Paris Cit\'e, CEA, CNRS, AIM, 91191, Gif-sur-Yvette, France\label{aff26}
\and
Mullard Space Science Laboratory, University College London, Holmbury St Mary, Dorking, Surrey RH5 6NT, UK\label{aff27}
\and
INAF-Osservatorio di Astrofisica e Scienza dello Spazio di Bologna, Via Piero Gobetti 93/3, 40129 Bologna, Italy\label{aff28}
\and
Universit\'e Lyon 1, CNRS/IN2P3, IP2I Lyon, Villeurbanne, France\label{aff29}
\and
INFN-Bologna, Via Irnerio 46, 40126 Bologna, Italy\label{aff30}
\and
Aix-Marseille Universit\'e, CNRS/IN2P3, CPPM, Marseille, France\label{aff31}
\and
Department of Physics, University of Oxford, Keble Road, Oxford OX1 3RH, UK\label{aff32}
\and
Institute of Theoretical Astrophysics, University of Oslo, P.O. Box 1029 Blindern, 0315 Oslo, Norway\label{aff33}
\and
Caltech/IPAC, 1200 E. California Blvd., Pasadena, CA 91125, USA\label{aff34}
\and
Leiden Observatory, Leiden University, Einsteinweg 55, 2333 CC Leiden, The Netherlands\label{aff35}
\and
Max-Planck-Institut f\"ur Astronomie, K\"onigstuhl 17, 69117 Heidelberg, Germany\label{aff36}
\and
NASA Goddard Space Flight Center, Greenbelt, MD 20771, USA\label{aff37}
\and
Universit\'e de Gen\`eve, D\'epartement de Physique Th\'eorique and Centre for Astroparticle Physics, 24 quai Ernest-Ansermet, CH-1211 Gen\`eve 4, Switzerland\label{aff38}
\and
INAF-Istituto di Astrofisica e Planetologia Spaziali, via del Fosso del Cavaliere, 100, 00100 Roma, Italy\label{aff39}
\and
Telespazio UK S.L. for European Space Agency (ESA), Camino bajo del Castillo, s/n, Urbanizacion Villafranca del Castillo, Villanueva de la Ca\~nada, 28692 Madrid, Spain\label{aff40}
\and
Waterloo Centre for Astrophysics, University of Waterloo, Waterloo, Ontario N2L 3G1, Canada\label{aff41}
\and
Department of Physics and Astronomy, University of Waterloo, Waterloo, Ontario N2L 3G1, Canada\label{aff42}
\and
Perimeter Institute for Theoretical Physics, Waterloo, Ontario N2L 2Y5, Canada\label{aff43}
\and
Centre National d'Etudes Spatiales -- Centre spatial de Toulouse, 18 avenue Edouard Belin, 31401 Toulouse Cedex 9, France\label{aff44}
\and
Institute of Space Science, Str. Atomistilor, nr. 409 M\u{a}gurele, Ilfov, 077125, Romania\label{aff45}
\and
Dipartimento di Fisica e Astronomia "G. Galilei", Universit\`a di Padova, Via Marzolo 8, 35131 Padova, Italy\label{aff46}
\and
INFN-Padova, Via Marzolo 8, 35131 Padova, Italy\label{aff47}
\and
Universit\"at Bonn, Argelander-Institut f\"ur Astronomie, Auf dem H\"ugel 71, 53121 Bonn, Germany\label{aff48}
\and
Centro de Investigaciones Energ\'eticas, Medioambientales y Tecnol\'ogicas (CIEMAT), Avenida Complutense 40, 28040 Madrid, Spain\label{aff49}
\and
Port d'Informaci\'{o} Cient\'{i}fica, Campus UAB, C. Albareda s/n, 08193 Bellaterra (Barcelona), Spain\label{aff50}
\and
Cosmic Dawn Center (DAWN)\label{aff51}
\and
Niels Bohr Institute, University of Copenhagen, Jagtvej 128, 2200 Copenhagen, Denmark\label{aff52}
\and
Universidad Polit\'ecnica de Cartagena member of European University of Technology EUt+, Departamento de Electronica y Tecnolog\'ia de Computadoras, Plaza del Hospital 1, Cartagena, 30202, Spain\label{aff53}
\and
Department of Physics, P.O. Box 64, University of Helsinki, 00014 Helsinki, Finland\label{aff54}
\and
Helsinki Institute of Physics, Gustaf H{\"a}llstr{\"o}min katu 2, University of Helsinki, 00014 Helsinki, Finland\label{aff55}
\and
University Observatory, LMU Faculty of Physics, Scheinerstr.~1, 81679 Munich, Germany\label{aff56}
\and
Instituto de F\'isica Te\'orica UAM-CSIC, Campus de Cantoblanco, 28049 Madrid, Spain\label{aff57}
\and
Center for Astrophysics and Cosmology, University of Nova Gorica, Nova Gorica, Slovenia\label{aff58}}

\abstract{Stellar streams are faint elongated structures consisting of tidal debris from disrupted globular clusters and dwarf galaxies. We report the discovery of \ncand new stream candidates in the Milky Way halo, identified through the application of a matched filter to $1400\,\mathrm{deg}^2$ of Euclid DR1 southern data in \IE and $\IE-\HE$; we also recover five and extend two known streams. The new candidates lie at distances ranging from 11 to \qty{37}{\kpc}, with Poisson significances between 5.8 and 11.3 and surface brightnesses between 33.5 and 36.1\,mag\,arcsec$^{-2}$ in \IE. Some of these may extend known streams, one lies near the Large Magellanic Cloud, and two exhibit kinked tracks. With only a tenth of its final area, \Euclid already reveals a population of extremely faint stream candidates, a preview of what the full survey will find.}

%
%
%
%
   \titlerunning{\Euclid\/: DR1 -- New stellar streams in the Milky Way halo}
   \authorrunning{M. P\'elissier et al.}
   
   \maketitle
%
%
%
%
   
\section{\label{sc:Intro}Introduction}
Stellar streams, the tidal debris of disrupted globular clusters (GCs) and dwarf galaxies, are versatile probes of the Milky Way and its assembly history \citep[e.g.,][]{newberg:2016, 2020ARA&A..58..205H, bonaca:2024}. Their tracks constrain the mass and shape of the dark matter halo \citep{bonaca:2018} and the mass of the Large Magellanic Cloud \citep{Erkal:2019,Shipp:2021}. Gaps and density fluctuations along cold GC streams are a promising probe of encounters with dark matter subhaloes \citep[e.g.,][]{bovy:2017, bonaca:2019, nibauer:2025}.

Streams have been found in large numbers in wide-field surveys \citep{Mateu:2023}, either from the coherent motion of their members in \Gaia astrometry \citep[e.g.,][]{price-whelan:2018, malhan:2018}, or as stellar overdensities in photometric surveys such as the Sloan Digital Sky Survey \citep[SDSS;][]{2009ApJ...693.1118G}, the Pan-STARRS1 $3\pi$ survey \citep{2016MNRAS.463.1759B}, and the Dark Energy Survey \citep[DES;][]{Shipp:2018}. These photometric searches select stars with an isochrone matched filter \citep{rockosi:2002b}, which reaches the faintest and most distant streams in deep data \citep{Shipp:2018}.

\Euclid \citep{EuclidSkyOverview} is well suited to extend these searches. The Euclid Wide Survey (EWS) will cover about \qty{14\,000}{\mathrm{deg}^2} in the visible \IE band of the VIS instrument \citep{EuclidSkyVIS} and the near-infrared \YE, \JE, and \HE bands of the NISP instrument \citep{EuclidSkyNISP}. The VIS resolution (full width at half maximum of \ang{;;0.13}; \citealt{EuclidSkyOverview}) separates stars from galaxies at faint magnitudes, significantly mitigating a major limitation of stream studies from ground-based surveys \citep[e.g.,][]{pelissier2026}. While the \Euclid Quick Data Release (\citeyear{Q1cite}; Q1 hereafter) demonstrated the potential for studying tidal features with \Euclid \citep[e.g.,][]{massari:2025}, the footprint only covers \qty{63}{\mathrm{deg}^2} while Milky Way streams can span tens of degrees. Therefore, the DR1 \citep{DR1cite}, is the first release with enough area to search for them.

In this Letter, we conduct a search for Milky Way stellar streams in Euclid DR1 data.
We recover the known streams that cross its footprint and report \ncand new candidates. We present the data set in Sect.~\ref{sec:euclid}, the detection method in Sect.~\ref{sec:analysis}, the results in Sect.~\ref{sec:results}, and we conclude in Sect.~\ref{sec:conclusion}.

\section{Euclid DR1 data}\label{sec:euclid}

\begin{figure*}[t]
\centering
\includegraphics[width=0.87\textwidth]{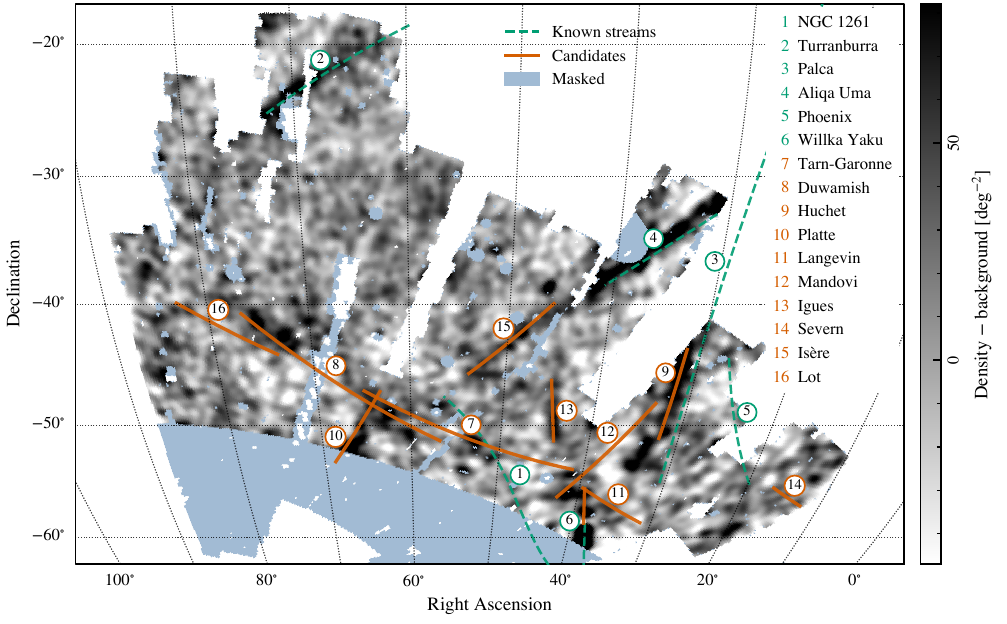}
\caption{Background-subtracted matched filter map of the DR1 southern footprint, for an illustrative distance modulus of $\mu=17.6$; streams far from this $\mu$ do not necessarily stand out in this map. 
Blue areas show the masks defined in Sect.~\ref{sec:euclid}. Dashed-green lines show the known streams detected in DR1 data, and solid-orange lines the great-circle arcs between the endpoints of the candidates (Sect.~\ref{sec:analysis}). For readability, \candname{2} and \candname{16} are drawn as single arcs; their segments are shown in Appendix~\ref{app:candetails}.}
\label{fig:euclidmaps}
\end{figure*}

\Euclid DR1 covers about $2000\,\mathrm{deg}^2$ of the EWS \citep{DR1-TP001}. The median $5\,\sigma$ image depths measured in empty apertures of \ang{;;2} diameter are 25.69, 24.14, 24.29, and 24.28 in \IE, \YE, \JE, and \HE bands, respectively \citep[][Table~2]{DR1-TP028}. As streams often extend tens of degrees, we search the most homogeneous part ($\ang{10}\le\RA\le\ang{88}$) of the largest contiguous block in the south \citep{DR1-TP001}, which covers about \qty{1400}{\mathrm{deg}^2} before masking. We also inspected the northern area but found no convincing stream candidates.

We use the template-fitting fluxes of the DR1 MERge processing function catalogues \citep{DR1-TP009}. The \IE flux is \code{FLUX_VIS_TO_H_TEMPLFIT}, measured on the VIS image matched to the \HE point-spread function, so that the $\IE-\HE$ colour of each source is measured consistently. We keep sources with \code{SPURIOUS_FLAG} $=0$, \code{SPURIOUS_PROB} $\le0.2$, and \code{DET_QUALITY_FLAG} $=0$. Since the analysis uses only \IE and \HE (Sect.~\ref{sec:analysis}), we also require magnitude uncertainties $\le 0.2$ in both bands, corresponding to S/N $\gtrsim5$.

The stream signal is diluted by the background of unresolved galaxies at faint magnitudes. We therefore favour purity and select stars with \code{POINT_LIKE_PROB} $\ge0.5$, \code{ELLIPTICITY} $\le0.2$, and $-3.25\le\code{MUMAX_MINUS_MAG}\le-2.7$ \citep{Q1-SP061}. We tested other \code{POINT_LIKE_PROB} thresholds, a more complete star selection used for dwarf galaxies \citep{DR1-Gatto}, and an \code{XGBoost} classifier trained on Euclid Q1: none of them improved (and some even degraded) the detection maps. Unlike compact dwarf galaxies, streams are extended with low-contrast features, so their detection depends more on the sample purity and background homogeneity than on the sample completeness. We deredden the magnitudes with the \code{GAL_EBV} column of the \Planck $E(B-V)$ map \citep{planckcollaboration:2014} and the coefficients $R_{\IE}=2.28$ and $R_{\HE}=0.51$ \citep{DR1-Gatto}; all magnitudes reported in this Letter are dereddened.

We further clean the catalogue by removing sources in masked regions of the sky, defined on a \healpix map \citep{gorski:2005} with $\code{NSIDE}=2048$, before applying the matched filter (Sect.~\ref{sec:analysis}). Pixels with effective coverage below 0.5 are masked because gaps, edges, and bleed trails can produce spurious linear features in the density maps \citep{DR1-TP028}.
Dwarf galaxies and GCs from the Local Volume Database (LVDB; \citealt{2025OJAp....8E.142P}) -- whose stars would leak into the maps -- are masked by their LVDB-defined ellipses, their semi-major axis taken to be $k$ times the half-light radius $r_\mathrm{h}$. We set $k$ empirically to limit residual inhomogeneities in the searched maps, and use 6.5 and 11 for the Large and Small Magellanic Clouds (LMC and SMC), 4 for dwarf galaxies (8 for Fornax), and 30 for globular clusters (50 for NGC\,1851). Following the DR1 photometric masking procedure \citep{DR1-TP028}, we also mask bright galaxies of the Siena Galaxy Atlas \citep{moustakas:2023} with HyperLEDA magnitudes brighter than 16.5 using circles of radius $2.5$ times the diameter of the 26\,mag\,arcsec$^{-2}$ isophote. The final footprint used for the analysis is shown in Fig.~\ref{fig:euclidmaps}.

\begin{table*}
\caption{Stream candidates properties in Euclid DR1.}
\label{tab:candidates}
\centering
\footnotesize
\setlength{\tabcolsep}{2.5pt}
\renewcommand{\arraystretch}{1.25}
\begin{tabular}{lccccccccccccc}
\hline\hline
\noalign{\vskip 2pt}
Name & $\alpha_1$ & $\delta_1$ & $\alpha_2$ & $\delta_2$ & $\mu$ & $L$ & $w$ & $\mu_{\IE}$ & $M_\mathrm{prog}$ & Age & $Z$ & $N_\star$ & $\alpha$ \\
 & deg & deg & deg & deg & mag (kpc) & deg (kpc) & deg (pc) & mag\,arcsec$^{-2}$ & $10^{4}\,M_\odot$ & Gyr & $10^{-4}$ &  &  \\
\noalign{\vskip 2pt}
\hline
\noalign{\vskip 2pt}
Tarn-Garonne & $64.93$ & $-47.08$ & $41.28$ & $-53.80$ & $16.64^{+0.04}_{-0.07}$ ($21.3$) & $16.4$ ($6.1$) & $0.29$ ($108$) & $34.5$ & $\phantom{0}17\phantom{.0}$ & $11.3^{+1.2}_{-0.9}$ & $8.4^{+1.2}_{-2.2}$ & $517$ & $11.3$ \\
Duwamish & $76.73$ & $-40.75$ & $56.80$ & $-51.30$ & $17.30^{+0.04}_{-0.04}$ ($28.9$) & $17.3$ ($8.7$) & $0.44$ ($220$) & $35.4$ & $\phantom{0}75\phantom{.0}$ & $\phantom{0}9.3^{+0.3}_{-0.2}$ & $2.9^{+0.5}_{-0.7}$ & $467$ & $11.2$ \\
Huchet$^{\star}$ & $31.53$ & $-43.66$ & $32.19$ & $-51.10$ & $17.46^{+0.06}_{-0.05}$ ($31.0$) & $\phantom{0}7.5$ ($4.0$) & $0.43$ ($235$) & $35.1$ & $\phantom{0}89\phantom{.0}$ & $13.1^{+0.3}_{-0.7}$ & $1.7^{+1.1}_{-0.5}$ & $353$ & $10.8$ \\
Platte & $68.79$ & $-53.12$ & $63.25$ & $-47.13$ & $17.64^{+0.09}_{-0.06}$ ($33.8$) & $\phantom{0}7.0$ ($4.1$) & $0.24$ ($144$) & $34.7$ & $\phantom{0}16\phantom{.0}$ & $\phantom{0}9.7^{+0.8}_{-0.5}$ & $3.2^{+1.9}_{-1.2}$ & $276$ & $\phantom{0}8.3$ \\
Langevin$^{\star}$ & $31.39$ & $-58.58$ & $39.56$ & $-55.45$ & $15.23^{+0.05}_{-0.04}$ ($11.1$) & $\phantom{0}5.4$ ($1.1$) & $0.82$ ($159$) & $33.6$ & $196\phantom{.0}$ & $13.1^{+0.3}_{-0.6}$ & $1.6^{+0.4}_{-0.2}$ & $910$ & $\phantom{0}8.1$ \\
Mandovi & $42.49$ & $-56.24$ & $33.51$ & $-48.14$ & $16.71^{+0.08}_{-0.07}$ ($22.0$) & $\phantom{0}9.8$ ($3.8$) & $0.07$ \phantom{0}($26$) & $33.7$ & $\phantom{00}0.2$ & $\phantom{0}9.9^{+1.2}_{-0.6}$ & $4.9^{+2.0}_{-1.5}$ & $170$ & $\phantom{0}7.6$ \\
Igues & $43.98$ & $-51.31$ & $45.08$ & $-46.19$ & $17.35^{+0.10}_{-0.09}$ ($29.5$) & $\phantom{0}5.2$ ($2.7$) & $0.28$ ($145$) & $35.0$ & $\phantom{0}22\phantom{.0}$ & $11.9^{+1.2}_{-1.4}$ & $4.5^{+3.5}_{-2.3}$ & $160$ & $\phantom{0}6.8$ \\
Severn$^{\star}$ & $12.38$ & $-57.06$ & $16.68$ & $-55.45$ & $16.48^{+0.10}_{-0.07}$ ($19.8$) & $\phantom{0}2.9$ ($1.0$) & $0.18$ \phantom{0}($62$) & $33.5$ & $\phantom{00}5\phantom{.0}$ & $11.9^{+1.0}_{-1.4}$ & $2.1^{+1.9}_{-0.7}$ & $149$ & $\phantom{0}6.7$ \\
Isère$^{\star}$ & $45.67$ & $-39.94$ & $53.84$ & $-45.63$ & $17.85^{+0.19}_{-0.13}$ ($37.2$) & $\phantom{0}8.3$ ($5.4$) & $0.31$ ($201$) & $36.1$ & $\phantom{0}35\phantom{.0}$ & $12.1^{+1.0}_{-1.4}$ & $4.1^{+3.6}_{-2.1}$ & $135$ & $\phantom{0}6.3$ \\
Lot & $73.61$ & $-44.05$ & $82.96$ & $-39.90$ & $16.16^{+0.04}_{-0.06}$ ($17.1$) & $\phantom{0}8.1$ ($2.4$) & $0.16$ \phantom{0}($47$) & $33.6$ & $\phantom{00}2\phantom{.0}$ & $11.2^{+1.0}_{-0.7}$ & $8.3^{+1.2}_{-1.9}$ & $277$ & $\phantom{0}5.8$ \\
\noalign{\vskip 2pt}
\hline
\end{tabular}
\tablefoot{Parentheses give the heliocentric distance and the physical $L$ and $w$. $\mu_{\IE}$ is the surface brightness, $M_\mathrm{prog}$ the progenitor mass, $Z$ the metallicity, $N_\star$ the number of stream stars, and $\alpha$ the detection significance. Uncertainties are 68.3\% intervals. $^{\star}$~Candidates near known streams (Appendix~\ref{app:candetails}).}
\end{table*}

\section{Analysis}
\label{sec:analysis}
We follow the search method developed for DES \citep{Shipp:2018}, with a few changes tailored to \Euclid data.
We assume that stream member stars share an age, metallicity, and distance; so they lie close to a single isochrone in the colour--magnitude diagram. We select them in \IE versus $\IE-\HE$ around a \citet{dotter:2016} isochrone of age \qty{13}{\Gyr} and $\feh=-1.9$, taken from its implementation in \code{ugali} \citep{Bechtol:2015,drlica-wagner:2020a}. At each distance modulus $\mu$, a star is kept if
\[
    -E\,\sigma\!\left(\IE^{\rm iso}\!+\!\frac{\Delta\mu}{2}\right) - C
    < (\IE-\HE) - (\IE-\HE)^{\mathrm{iso}} <
    E\,\sigma\!\left(\IE^{\rm iso}\!-\!\frac{\Delta\mu}{2}\right) + C \, ,
    \label{eq:matchfilter}
\]
where $(\IE-\HE)^{\mathrm{iso}}$ is the isochrone colour at the magnitude of the star, $\sigma(\IE)$ is the photometric uncertainty in the \IE band broadened by a symmetric magnitude $\Delta \mu=0.5$, and $E$ and $C$ are broadening factors for the selection region around the isochrone \citep{balbinot:2016, Shipp:2018}.
Here, the photometric uncertainty, $\sigma(\IE)=0.001+\exp[(\IE-28.90)/1.45]$, is fitted to the median uncertainties of the DR1 stars.
Relative to the selection of \citet{Shipp:2018}, we tune the parameters to maximise the detection significance of the known ATLAS--Aliqa Uma (AAU) stream \citep{koposov:2014, Shipp:2018, Li:2021}, leading to $E=3$ and $C=0.05$. We remove stars redder than $\IE-\HE=0.55-\sigma(\IE)$ to reject foreground M dwarfs and background galaxies with colours that scatter widely at faint magnitudes \citep{pelissier2026}.
We also exclude the red giant branch since faint streams have too few giants to stand out over the foreground.

The selected stars are counted in \healpix pixels with $\code{NSIDE}=512$ (\ang{0.11}), for distance moduli from 15 to 22 in steps of 0.1. The counts are smoothed with a Gaussian kernel of \ang{0.3} \citep{Shipp:2018}. 
To correct for the masks and the uneven coverage, we divide the smoothed counts by a map of the mean effective coverage \citep{DR1-TP028} outside the masks (Sect.~\ref{sec:euclid}), computed on the same \healpix grid and smoothed with the same Gaussian kernel.

The background is subtracted via a fifth-order two-dimensional polynomial fit to the unmasked pixels. We identify stream candidates by visual inspection of the residual maps viewed in sequence over all distance moduli (Fig.~\ref{fig:euclidmaps} shows one at $\mu=17.6$), looking for features that persist over neighbouring values.

For each candidate, two endpoints chosen by eye define a great circle, which sets the equator ($\phi_2=0$) of a stream-aligned frame $(\phi_1,\phi_2)$.
We then apply the following steps to confirm the overdensity as a possible stream candidate: (1) fit its width, (2) define on- and off-stream regions, (3) plot the associated Hess diagrams, and (4) fit the on-stream isochrone. In more detail:
\begin{enumerate}
    \item We fit the $\phi_2$ profile of the stars between the endpoints (corrected for masks and coverage) with a linear background plus a Gaussian (width $\width$ and free centre).
    \item The on-stream region, $|\phi_2|<1.4\,\width$, maximises the significance of a Gaussian stream in a uniform foreground \citep{pelissier2026}. The off-stream region, $3.5\,\width<|\phi_2|<6\,\width$, samples the foreground.
    The significance of the candidate is $\alpha=(N_\mathrm{on}-N_\mathrm{off})/\sqrt{N_\mathrm{off}}$, where $N_\mathrm{on}$ is the number of matched filter stars in the on-stream region and $N_\mathrm{off}$ the number expected there from the off-stream density.
    \item The Hess diagram of the candidate is the density of the on-stream stars minus that of the off-stream stars, each normalised by its unmasked area. The distance modulus that maximises $\alpha$ gives a first distance estimate.
    \item We fit an isochrone to the stars brighter than $\IE=24.5$ by sampling a two-dimensional binned Poisson likelihood in the colour--magnitude space with a Markov chain Monte Carlo (MCMC). The fit gives the distance modulus, age, metallicity $Z$, and number $N_\star$ that belong to the stream. A matched filter built on this isochrone gives new density maps, from which steps~1 to 3 are repeated once. The endpoints are then shifted to centre the profile at $\phi_2=0$.
\end{enumerate}
The on-stream region is considered a stream candidate if it shows a clear overdensity both in the matched filter maps and along the isochrone in its Hess diagram, and if its depth and dust maps show no feature along it. Its Hess diagram must also show no overdensity along the isochrone when the on-stream region is shifted by $3.5\,\width$ off the stream (null test). 

As further tests, we explored combining additional \Euclid bands and using a weighted matched filter, but this gave the same candidates, with no gain in significance. 
We also searched the on-stream regions for kinematic counterparts among BHB stars \citep{Yu:2024} and RR Lyrae \citep{Li:2023,Stringer:2021} from external catalogues. We selected them by distance and reflex-corrected \Gaia DR3 proper motion along the track, and compared them with control strips offset in $\phi_2$.
However, we did not find a sufficiently clear signal from these stars alone, though we expect future spectroscopic surveys such as S$^5$ \citep{Li:2019} and 4MOST \citep{deJong:2019} to improve the sensitivity to these tracers. Two limits of the search remain: first, all our candidates have $\alpha\gtrsim 5$ (standard discovery level), but we do not account for the number of trials for our visual searches; second, the completeness of a search by eye along straight tracks is also unknown, as curved or kinked streams will have lower significance.

\begin{figure*}[t]
\centering
\includegraphics[width=0.9\textwidth]{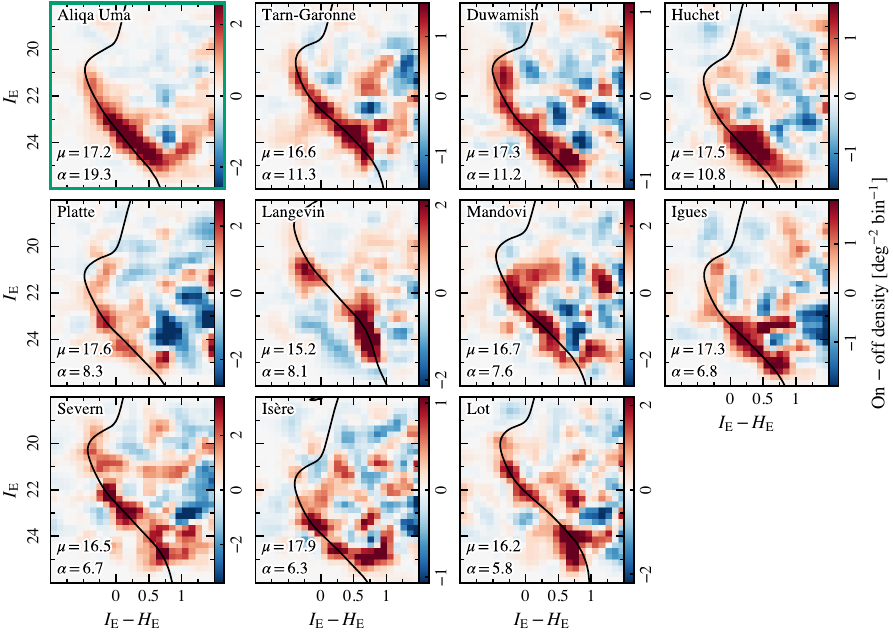}
\caption{Background-subtracted Hess diagrams of the candidates. Each panel shows the on-stream minus off-stream density, normalised by area. Panels are ordered by decreasing significance $\alpha$; the top-left panel is \AAU, used to tune the matched filter. Solid black lines show the fitted isochrones.
}
\label{fig:hessgrid}
\end{figure*}

\section{Results}\label{sec:results}

We identify \ncand stream candidates in the southern DR1 area (shown in Fig.~\ref{fig:euclidmaps}), with significances ranging from $\alpha=11.3$ down to 5.8. We show their Hess diagrams in Fig.~\ref{fig:hessgrid}. The main-sequence turn-offs of the candidates constrain their distance moduli better than their ages and metallicities.
Table~\ref{tab:candidates} lists these properties, along with physical properties (distance, progenitor mass, and surface brightness) derived in Appendix~\ref{app:derived}. The stream candidates reside between 11 and \qty{37}{\kpc}, extend from \ang{3} to \ang{17}, with very faint surface brightnesses between 33.5 and 36.1\,mag\,arcsec$^{-2}$ in \IE. 

We note that most of the DR1 area lies in the DES footprint searched by \citet{Shipp:2018}. We recover the known streams \AAU, Turranburra, and Willka Yaku \citep{Shipp:2018}, and also Phoenix \citep{balbinot:2016} and NGC\,1261 \citep{Leon2000,Shipp:2018}. However, most of the search sensitivity comes from faint main-sequence stars, which the depth of DR1 and the resolution of VIS separate better from the faint galaxies that dominate ground-based star samples. This raises the contrast of the candidates against the background and explains why they were not detected in DES.

Most candidates are thin: seven have Gaussian widths between 26 and \qty{160}{\pc}, typical of GC streams \citep{Erkal:2016}. Their progenitors are therefore more likely to be GCs than dwarf galaxies.
The candidates \candname{2}, \candname{6}, and \candname{21} have widths between 200 and \qty{235}{\pc}, suggesting a possible dwarf galaxy origin. However, width alone does not determine the nature of the progenitor, since it also depends on the orbit and on projection; velocity dispersions and metallicity spreads are needed \citep{Li:2022}. We find no progenitor remnant along any candidate track.

All the candidates are detailed in Appendix~\ref{app:candetails}. In particular, two candidates consist of three segments whose distance moduli, fitted separately, increase along the track: from 17.1 to 17.6 for \candname{2}, and from 16.5 to 16.7 for \candname{16}. In each case, the segments are consistent with a single stream whose track shows kinks. These two streams and \candname{5} lie close to the LMC in projection. In this region, the LMC can bend stream tracks, as it does for the Orphan--Chenab stream \citep{Erkal:2019,Koposov:2023}. The kinks could also trace encounters with other perturbers of the Galactic potential such as dark matter subhaloes \citep{Erkal:2015}.

Some candidates lie near known streams: (i) 
\candname{6} lies within Cetus--Palca \citep{Thomas:2022}, but is narrower ($\width=\ang{0.4}$ compared to \ang{1});
(ii)
\candname{13} lies within a larger and more diffuse overdensity, possibly associated with NGC\,1261, and overlaps with the \code{STREAMFINDER} members of stream~12 of \citet{ibata:2024II};
(iii)
\candname{8} starts about \ang{2} from Phoenix \citep{balbinot:2016,Shipp:2018}, but extending it would need a strong kink, testable with kinematics;
(iv)
\candname{21} starts about \ang{4} east of the perturbed \AAU \citep{Shipp:2018,Li:2021} and may extend it, despite a tilted track.
We see no evidence of other streams included in the \code{galstreams} library \citep{Mateu:2023}.

We also identify extensions of known streams (Appendix~\ref{app:extensions}) that we do not list as candidates: we detect a \ang{3} northern extension of Willka Yaku \citep{Shipp:2018} and a \ang{1.5} extension of the tidal tails of the globular cluster Eridanus \citep{Myeong:2017}.

\section{Conclusion}\label{sec:conclusion}

We searched about \qty{1400}{\mathrm{deg}^2} of the Euclid DR1 area for stellar streams with a matched filter in \IE and $\IE-\HE$.
Besides the known streams in the area, the search reveals \ncand new stream candidates between 11 to \qty{37}{\kpc}, with surface brightnesses of 33.5 to 36.1\,mag\,arcsec$^{-2}$ in \IE. The kinked tracks of two of them and the proximity of three to the LMC make these candidates promising probes of the Galactic potential (e.g., perturbations by the LMC and
dark matter subhaloes).

The search area is only a tenth of the EWS footprint, which will extend the search over both the northern and southern sky. Upcoming \Gaia releases \citep{gaia:2016}
and spectroscopy will add kinematic measurements, while \LSST \citep{Ivezic:2019} and \RomanST \citep{spergel:2015} will provide deep, multi-band photometry. Together, these data will map faint streams across the sky and probe the dark matter halo of the Milky Way.

\begin{acknowledgements}
\AckDRone
\AckEC
The authors acknowledge support from the DiRAC Institute in the Department of Astronomy at the University of Washington. The DiRAC Institute is supported through generous gifts from the Charles and Lisa Simonyi Fund for Arts and Sciences, Janet and Lloyd Frink, and the Washington Research Foundation.
This material is based upon research supported by the Chateaubriand Fellowship of the Office for Science \& Technology of the Embassy of France in the United States. A.P. also acknowledges support from the Eckhardt Fellowship at the University of Chicago.
{\it The candidates are named after rivers from the authors' home regions, with approximate English pronunciations in parentheses. From Hexagonal France: \candname{1} (\textit{EEG}), \candname{1617} (\textit{TARN ga-RON}), \candname{25} (\textit{LOT}), \candname{6} (\textit{oo-SHAY}) and \candname{21} (\textit{ee-ZAIR}); from French R\'eunion: \candname{13} (\textit{lahn-zhuh-VAN}); from the United States: \candname{2} (\textit{doo-WAH-mish}), \candname{5} (\textit{PLAT}) and \candname{8} (\textit{SEV-ern}); and from India: \candname{7} (\textit{mahn-DOH-vee}).}

\end{acknowledgements}

%
%

\bibliography{Euclid, DR1, streams} 
%
%

%

\begin{appendix}

\section{Derived properties of stream candidates}
\label{app:derived}
Table~\ref{tab:candidates} lists the fitted properties of each candidate, as obtained in Sect.~\ref{sec:analysis}: endpoints, distance modulus $\mu$, Gaussian width $\width$, age, metallicity, number of stars $N_\star$, and significance $\alpha$. Following \citet{Shipp:2018}, we derive from them the physical length and width, the surface brightness, and the progenitor mass, reported in the remaining columns of the Table.

\paragraph{Physical sizes.} The angular length $\ell$ is the great-circle separation of the two endpoints. We convert $\mu$, $\ell$, and $\width$ into a heliocentric distance and a physical length $L$ and width $\omega$ with \code{astropy} \citep{astropy:2013, astropy:2018, astropy:2022}.

\paragraph{Surface brightness.} The on-stream region, $|\phi_2|\le1.4\,\width$ between the endpoints (Sect.~\ref{sec:analysis}), holds 84\% of the stars of a Gaussian stream, of which $N_\star$ are brighter than $\IE=24.5$. We rescale $N_\star$ to the 68\% of the stars within $|\phi_2|\le\width$, and convert it into a total \IE magnitude with the fitted isochrone \citep{dotter:2016}; it is normalised so that it has $N_\star$ stars brighter than $\IE=24.5$. The flux of all the stars is summed, including those fainter than $\IE=24.5$. The observed surface brightness, $\mu_{\IE}$, is this magnitude spread over the area $2\,\width\ell$, in mag\,arcsec$^{-2}$. Since $N_\star$ is the fitted number of observed stars, this is an observed rather than intrinsic surface brightness; the latter would require a correction for the survey selection function (as illustrated, for instance, in \citealt{pelissier2026}).

For streams detected in multiple segments, such as \candname{2} and \candname{16} (Appendix~\ref{app:candetails}), the surface brightness is calculated using the summed lengths of the individual segments, excluding the gaps between them. This is consistent with $N_\star$, which includes only stars in the on-stream regions. By contrast, the reported length $L$ is measured as the separation between the two outermost endpoints and therefore includes the gaps.

\paragraph{Progenitor mass.} We estimate the progenitor mass, $M_{\rm prog}$, from the physical width with equation 28 of \citet{Erkal:2016}. The calculation requires the Milky Way mass enclosed within the Galactocentric radius of the stream, which we take from the \code{MilkyWayPotential2022} model of \code{gala} \citep{price-whelan:2017, price-whelan:2025}. This relation assumes a progenitor on a circular orbit in a spherical host, so the masses are order-of-magnitude estimates.

\section{Details of the candidates}\label{app:candetails}

\begin{figure*}[t]
\centering
\includegraphics[width=\textwidth]{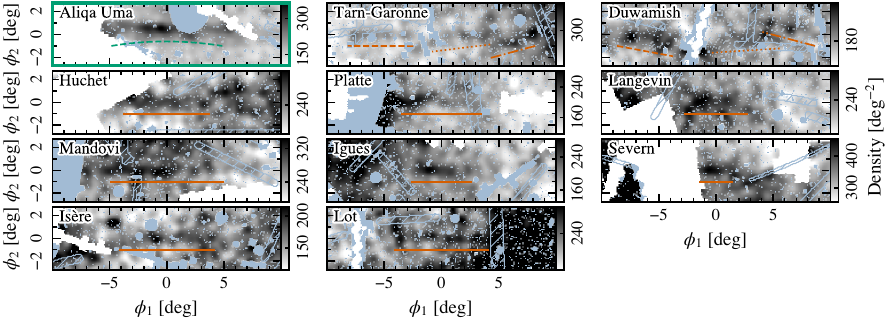}
\caption{Matched filter maps of the candidates. Each panel shows, in the frame of the stream, the density of the stars selected by the matched filter built on its fitted isochrone. Panels are ordered by decreasing significance $\alpha$, after \AAU (top left, framed), the known stream used to tune the matched filter. Lines show the fitted tracks, offset by \ang{-1} in $\phi_2$ to leave the overdensities visible. For \candname{2} and \candname{16}, the line styles mark the segments analysed independently (Appendix~\ref{app:segments}). Light-blue areas are masked, and hatched areas are masked known streams and other candidates. White areas lie outside the DR1 footprint.}
\label{fig:densitygrid}
\end{figure*}

\begin{figure}[t]
\centering
\includegraphics[width=\columnwidth]{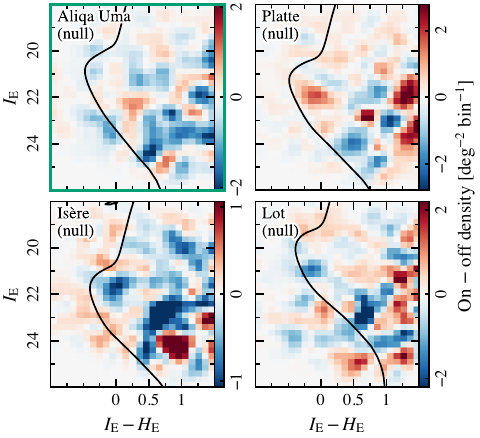}
\caption{Null-test Hess diagrams for \AAU (top-left panel) and three of our candidates. For each stream, the on-stream region is shifted off the stream, and the off-stream region is shifted by the same amount on the same side. The black solid line shows the isochrone fitted to each stream.}
\label{fig:nulltest}
\end{figure}

Figure~\ref{fig:densitygrid} shows the matched filter maps of the candidates at a single distance, based on the isochrone fit to their Hess diagrams (Fig.~\ref{fig:hessgrid}). For candidates with large distance gradients (e.g., \candname{1} or \candname{2}), the overdensity fades in parts of the track.
Figure~\ref{fig:nulltest} shows examples of the null tests for the known stream \AAU, the clear candidate \candname{5}, and the less confident candidates, \candname{21} and \candname{25}. None of the shifted Hess diagrams shows an overdensity along the fitted isochrone. This makes it less likely that the candidates are false positives.

\subsection{Candidates with several segments}\label{app:segments}

\candname{2} and \candname{16} are each composed of three segments, whose tracks are offset by kinks. In projection, both lie close to the LMC, which can bend stream tracks \citep{Erkal:2019, Vasiliev:2021}; other perturbers can also produce kinks, such as dark matter subhaloes \citep{ibata:2002}, globular clusters \citep{ferrone:2025}, or a time-dependent Galactic potential \citep{Arora:2025}.

\begin{table}
\caption{Segments of the multi-segment candidates.}
\label{tab:segments}
\centering
\small
\setlength{\tabcolsep}{3pt}
\renewcommand{\arraystretch}{1.1}
\begin{tabular}{llcccccc}
\hline\hline
\noalign{\vskip 2pt}
Stream & Segment & $\mu$ & $D_\odot$/kpc & $\alpha$ & $L$/deg & $w$/pc & $N_\star$ \\
\noalign{\vskip 2pt}
\hline
\noalign{\vskip 2pt}
Duwamish & 1 & $17.10$ & $26.3$ & $\phantom{0}9.4$ & $\phantom{0}5.0$ & $190$ & $245$ \\
 & 2 & $17.34$ & $29.4$ & $\phantom{0}7.0$ & $\phantom{0}6.1$ & $270$ & $163$ \\
 & 3 & $17.55$ & $32.4$ & $\phantom{0}4.6$ & $\phantom{0}4.8$ & $200$ & $\phantom{0}91$ \\
 & All & $17.30$ & $28.9$ & $11.2$ & $17.3$ & $220$ & $467$ \\
\noalign{\vskip 4pt}
Tarn-Garonne & 1 & $16.45$ & $19.5$ & $\phantom{0}5.8$ & $\phantom{0}5.7$ & $\phantom{0}70$ & $140$ \\
 & 2 & $16.58$ & $20.7$ & $\phantom{0}5.6$ & $\phantom{0}5.1$ & $120$ & $122$ \\
 & 3 & $16.66$ & $21.5$ & $\phantom{0}7.6$ & $\phantom{0}4.1$ & $118$ & $255$ \\
 & All & $16.64$ & $21.3$ & $11.3$ & $16.4$ & $108$ & $517$ \\
\noalign{\vskip 2pt}
\hline
\end{tabular}
\tablefoot{Segments are numbered by increasing $\phi_1$ along the stream; ``All'' gives the fit of the whole stream, whose length is the span between its outer endpoints. $\mu$ is the distance modulus, $D_\odot$ the heliocentric distance, $\alpha$ the detection significance, $L$ the length, $w$ the width, and $N_\star$ the number of stream stars. The latter does not correspond to the sum of the segments, but to the number of stars in the whole stream, as fitted by the combined isochrone.}
\end{table}

\begin{figure}
\centering
\includegraphics[width=\columnwidth]{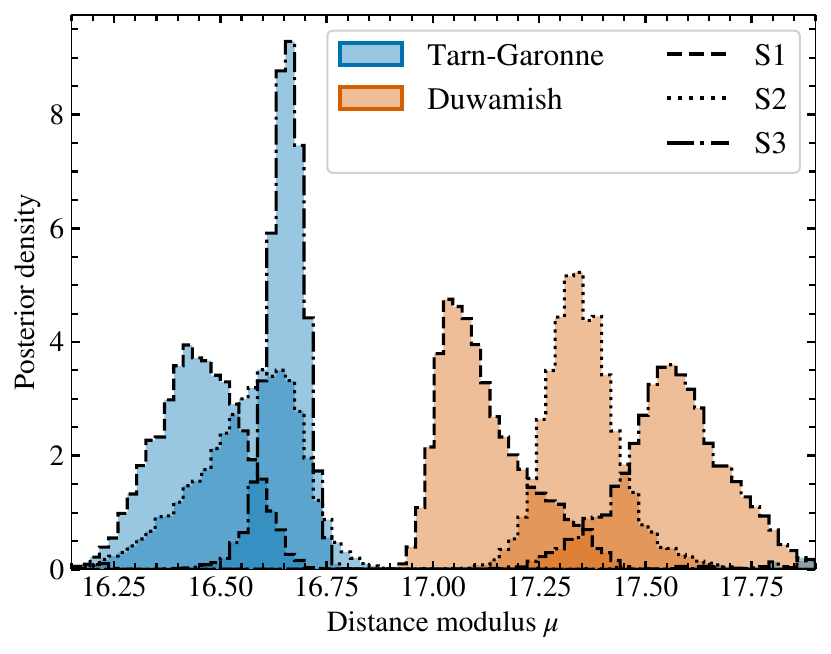}
\caption{Distance moduli of the segments. Posterior distributions of $\mu$ from the isochrone fits of the segments of \candname{16} (blue) and \candname{2} (orange), numbered by increasing $\phi_1$.}
\label{fig:mcmcdistance}
\end{figure}

Initially, we considered each segment of \candname{2} and \candname{16} as separate candidates. Table~\ref{tab:segments} lists their properties: the segments $S_i$ of each stream are numbered by increasing $\phi_1$, which runs from east to west for both streams (Fig.~\ref{fig:euclidmaps}).
We sample the distance, isochrone age, metallicity, and number of stars brighter than $\IE=24.5$ using an MCMC with a Poisson likelihood. We show only the marginalised distance distributions, which exhibit weak correlations with the other parameters. Figure~\ref{fig:mcmcdistance} shows the resulting posterior distributions of the distance moduli.
Both streams show a distance gradient along $\phi_1$. The distance modulus of \candname{2} increases from $\mu=17.1$ for its first segment to 17.6 for its third, and the gap between its first two segments coincides with a hole in the DR1 footprint. The gradient of \candname{16} is shallower, between $\mu=16.5$ and 16.7.
The segments were combined as follows to give the global stream properties reported in Table~\ref{tab:candidates}: endpoints are the two ends of the segments farthest apart (so the length includes the gaps); the width is the weighted mean (by their number of stars $N_\star$) of the widths of the segments; the Hess diagrams are summed and fit by a unique isochrone (without any shift in distance) -- the distance gradient thus smears the main-sequence turn-off of the Hess diagram (mostly for \candname{2}). 
As a result, the significance of each stream is higher than that of its segments; compare $\alpha$ in Table~\ref{tab:segments} and Table~\ref{tab:candidates}.

Finally, we observe that \candname{16} and \candname{2}
overlap in projection: the first segment of \candname{16} runs alongside the second and third segments of \candname{2}, separated by about \ang{1}. \candname{16} is closer by $\Delta\mu\approx1$  ($\Delta D \approx\qty{13}{\kpc}$), leading us to present them as two streams. However, a link between them cannot be excluded; testing it requires kinematic data, which is beyond the scope of this Letter.

\subsection{Candidates near known streams}\label{app:known}
Four candidates lie close to known streams in projection (Fig.~\ref{fig:euclidmaps}), so we discuss them separately from the rest.

\paragraph{\candname{6}.} This candidate lies within the southern part of the Cetus--Palca stream \citep{Shipp:2018,Thomas:2022,Yuan:2022}. It runs parallel to the ridgeline of Palca in DES (equation 7 of \citealt{Shipp:2018}) and \ang{1} to the east. \candname{6} is considerably narrower, with a width of $\width=\ang{0.43}$ (235\,pc), compared to the approximately $\width=\ang{1}$ of Palca. No broader component is detected in its transverse profile. With $\mu=17.5$, it is slightly closer than Palca, at $\mu=17.6$ to 17.8 \citep{Shipp:2018,Yuan:2022}, and the matched filter maps at $\mu=17.8$ show no other feature. \candname{6} could thus be a new, colder structure within the Cetus system, or an extension of Cetus--Palca.

\paragraph{\candname{13}.} This candidate follows the track of the stream of NGC\,1261 found by \code{STREAMFINDER} in \Gaia DR3 \citep{ibata:2024II}, about \ang{5} west of the cluster. It is part of a broader and more diffuse overdensity (Fig.~\ref{fig:densitygrid}). Its distance, \qty{11}{\kpc}, is however smaller than that of NGC\,1261, \qty{15.7}{\kpc} \citep{raso:2020}. We tried to extend \candname{13} towards the cluster, but the Hess diagrams of these extensions show no clear overdensity along the isochrone. Despite its high significance ($\alpha=8.1$), its broad extent, its diffuse appearance, and a background density that rises towards the LMC make its classification uncertain. Further investigation using proper motions and metallicity measurements is therefore needed.

\paragraph{\candname{8}.} This is the shortest candidate (with about \ang{3}) because it reaches the edge of the DR1 footprint. It still shows a clear overdensity in both the matched filter map and the Hess diagram. Its eastern end lies about \ang{2} from the southern end of Phoenix \citep{balbinot:2016,Shipp:2018}, at a similar distance. However, its track is aligned neither with the orbit of Phoenix nor with that of Tucana~III \citep{Shipp:2019}, the two closest known streams. A link with Phoenix would require a strong kink, which kinematic data in this area could test.

\paragraph{\candname{21}.} This candidate starts about \ang{4} east of \AAU \citep{Shipp:2018,Li:2021}, but is not a straightforward extension of it. The distance modulus of \candname{21}, $\mu=17.9$, would continue the gradient of \AAU, which increases from 17.0 to 17.4 towards its eastern end \citep{Li:2021}, but its track is tilted with respect to that of \AAU.

\subsection{Other candidates}\label{app:other}
The remaining candidates are not associated with known streams.

\paragraph{\candname{5}.} This is the closest candidate to the LMC, at about \ang{18} from its centre in projection  \citep{vandermarel:2013}. At \qty{34}{\kpc}, it lies about \qty{20}{\kpc} from the LMC, which makes it a prime target to study how the LMC perturbs streams. It is detected with $\alpha=8.3$, although we chose a conservative track, which stops before the dense regions of the LMC to keep its stars out of the matched filter. The stream may therefore extend further south. \candname{5} also crosses the second segment of \candname{2}, at a similar distance ($\mu=17.6$ and 17.3, respectively). Each is masked in the Hess diagram of the other, but some contamination between their Hess diagrams cannot be excluded.

\paragraph{\candname{7}.} This candidate shows clear overdensities in the matched filter map and along the isochrone in its Hess diagram (Fig.~\ref{fig:hessgrid}). At \qty{22}{\kpc}, it is the longest of the candidates made of a single segment (about \ang{10}). Fitting separately its two halves gives consistent distance moduli.

\paragraph{\candname{1}.} This candidate exhibits a clear linear feature, with no nearby stream that could contaminate its Hess diagram. Isochrone fits of its two halves give $\mu=17.7$ for $\phi_1<0$ and $\mu=17.2$ for $\phi_1>0$, that is, 35 and \qty{28}{\kpc}. This suggests a distance gradient along its \ang{5} track. Distances of individual members, such as RR Lyrae, could confirm this hypothesis.

\paragraph{\candname{25}.} This candidate, at $\mu=16.2$, runs parallel to the first segment of \candname{2}, about \ang{2} away, but is much closer ($\mu=17.1$ for that segment). Its distance modulus instead continues the gradient of \candname{16}, whose eastern end lies about \ang{7} to the west, although the two tracks are not aligned. Its Hess diagram shows a main sequence along the fitted isochrone. The known stream Wambelong \citep{Shipp:2018} crosses its frame near $\phi_1=\ang{4}$ and is masked there. Beyond this point, the density of the matched filter map rises (Fig.~\ref{fig:densitygrid}) because the field approaches the Galactic disc.

\section{Extensions of known streams}\label{app:extensions}

Some linear overdensities we detect are extensions of known streams (i.e., consistent distance modulus and isochrone). Therefore, they are not presented as new candidates and do not appear in Table~\ref{tab:candidates}. We analyse these extensions below.

\paragraph{Eridanus.}
\begin{figure}[t]
\centering
\includegraphics[width=\columnwidth]{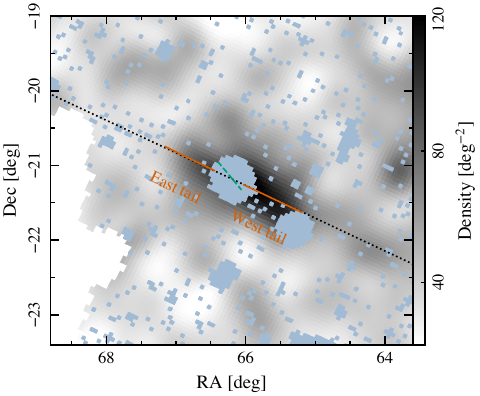}
\includegraphics[width=\columnwidth]{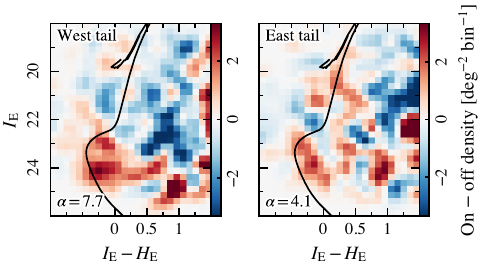}
\caption{Extension of the tidal tails of Eridanus. \emph{Top}: matched filter map around the cluster at $\mu=19.64$. The solid line shows the extension detected in DR1, the dotted line its orbit, and the dashed line the tails of \citet{Myeong:2017}. The cluster and the known tails are masked. \emph{Bottom}: Hess diagrams of the west and east tails (on-stream minus off-stream), with the isochrone of the cluster.}
\label{fig:eridanus}
\end{figure}

\citet{Myeong:2017} detected tidal tails around the outer-halo globular cluster Eridanus, out to \qty{18}{\arcminute} to the north-east and \qty{11}{\arcminute} to the south-west. We searched for their extension with a \citet{dotter:2016} isochrone of age \qty{10}{\Gyr} and $\feh=-1.45$ \citep{wang:2023:eridanus}, at $\mu=19.64$ \citep{baumgardt:2021}, and with bins of \ang{0.05} and a smoothing of \ang{0.2} suited to these narrow, faint tails. 

Beyond the known tails, we detect and show in Fig.~\ref{fig:eridanus} two tails on a common great circle, from $(\RA,\Dec)=(\ang{65.20},\ang{-21.63})$ to $(\ang{67.15},\ang{-20.75})$. Their track follows the orbit of the cluster, integrated over $\pm\qty{20}{\Myr}$ from the positions and velocities of \citet{baumgardt:2021} in the \code{MilkyWayPotential2022} model of \code{gala} \citep{price-whelan:2017,price-whelan:2025}. The west tail, which starts at the end of the known south-west tail, is about \ang{0.9} long (\qty{1.3}{\kpc}) with $\alpha=7.7$; the east tail is about \ang{0.7} long (\qty{1.1}{\kpc}) with $\alpha=4.1$. Together, they extend the tails of Eridanus from about \ang{0.5} to about \ang{2} end to end with a significance of $\alpha=8.2$. Their Hess diagrams show an excess on the turn-off and upper main sequence of the cluster isochrone, sparser for the east tail. A joint fit to both tails yields a width of $\width=\ang{0.38}$, corresponding to approximately \qty{560}{\pc}, with uncertainties of about 50\% due to limited statistics.

We stress that both tails pass the tests of Sect.~\ref{sec:analysis}. They are not caused by leakage from the cluster, whose surroundings and known tails are masked, nor from background galaxies, since enlarging the galaxy masks threefold does not decrease the signal. Their significance does not peak clearly at the distance of the cluster, so the tails alone do not constrain the distance.

\paragraph{Willka Yaku.}

\begin{figure}[t]
\centering
\includegraphics[width=\columnwidth]{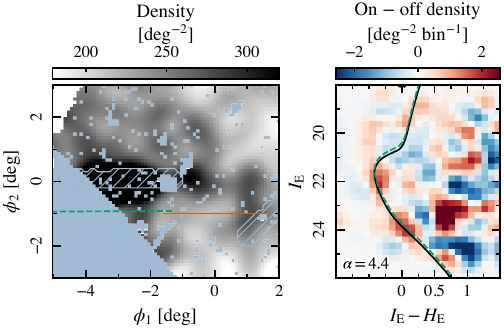}
\caption{Extension of Willka Yaku. \emph{Left}: matched filter map around the extension. The dashed green line shows the known track \citep{Shipp:2018}, whose hatched area is masked when characterising the extension; the solid orange line shows the track of the extension (tracks offset by \ang{-1}). \emph{Right}: Hess diagram of the extension, with the isochrone fitted to it (solid black line) and that of the known stream (dashed green line).}
\label{fig:wilka}
\end{figure}

We detect a northern extension of Willka Yaku \citep{Shipp:2018}, shown in Fig.~\ref{fig:wilka}. It extends the known track by about \ang{3}: it starts at its northern endpoint and is aligned with it. Its isochrone fit gives $\mu=17.9$, an age of \qty[parse-numbers=false]{10.8^{+1.2}_{-1.1}}{\Gyr}, and $Z=(5.5^{+2.8}_{-2.6})\times10^{-4}$, consistent with those of the known stream ($\mu=17.7$, \qty{11}{\Gyr}, and $Z=6\times10^{-4}$; \citealt{Shipp:2018}). With $\alpha=4.4$, it is our least significant detection, but its alignment with the known stream supports this interpretation.

\end{appendix}

\label{LastPage}
\end{document}